\documentclass[final,3p,times,twocolumn]{elsarticle}

\journal{Journal of Parallel and Distributed Computing}

\usepackage[T1]{fontenc}

\usepackage{amsmath,amssymb}
\usepackage{booktabs}
\usepackage{graphicx}
\usepackage{tabularx}
\usepackage{xurl}
\usepackage{xcolor}
\usepackage{placeins}
\usepackage{hyperref}
\hypersetup{
  colorlinks=true,
  linkcolor=blue!50!black,
  citecolor=blue!50!black,
  urlcolor=blue!50!black
}

\biboptions{numbers,sort&compress}

\newcommand{\paperfigure}[1]{\includegraphics[width=\linewidth]{#1}}

\begin{document}
\begin{frontmatter}

\title{When Does Periodic Synchronization Improve Time to Accuracy?
A Characterization of Data-Parallel Deep Learning over
Physical and Emulated Wide-Area Networks}

\author[aff1,aff2]{Imane Ettifouri\corref{cor1}}
\ead{imane_ettifouri@um5.ac.ma}
\ead[url]{https://orcid.org/0009-0005-3042-911X}
\cortext[cor1]{Corresponding author}

\author[aff1]{Mostapha Zbakh}
\ead{m.zbakh@um5r.ac.ma}
\ead[url]{https://orcid.org/0000-0002-1408-3850}

\author[aff2]{Claude Tadonki}
\ead{claude.tadonki@mines-paristech.fr}
\ead[url]{https://orcid.org/0000-0003-1194-6400}

\affiliation[aff1]{
  organization={ENSIAS, Mohammed V University},
  city={Rabat},
  country={Morocco}
}

\affiliation[aff2]{
  organization={Centre de Recherche en Informatique (CRI),
  MINES Paris--PSL},
  city={Fontainebleau},
  country={France}
}

\begin{abstract}
Distributed Data Parallel (DDP) communicates at every optimization step,
which can make communication the main training cost when workers are placed
at geographically separated sites. Periodic synchronization reduces the
number of collectives, but it can also change when the model reaches a target
accuracy. We compare DDP, LocalSGD, and Controlled Periodic Data Parallelism
(CPDP) through 87 training runs on four NVIDIA A100 GPUs. Each configuration
is repeated with three seeds and trained for 100 epochs. The evaluation covers
an intra-site baseline, the physical Nancy--Lille path, and three shaped-link
conditions that separate rate and delay changes. We report \emph{time to
target}, \emph{100-epoch training time}, and \emph{peak test accuracy}.
Here, $K$ denotes the synchronization period. LocalSGD at $K=32$ reaches
70\% test accuracy $2.35\times$ faster than DDP intra-site and
$3.87\times$ faster on Nancy--Lille. Under shaping, its speedup reaches
$5.47$--$6.69\times$, while its intra-site peak accuracy remains only
0.07 percentage points below DDP. CPDP improves peak accuracy by
0.23--0.48 percentage points over the corresponding LocalSGD configuration,
but takes 13--29\% longer to reach the target. At 8 ms egress delay, reducing
the configured rate from 2 Gb/s to 500 Mb/s increases time to target by
234--295\%, whereas increasing egress delay from 8 to 16 ms at 500 Mb/s adds
only 2.1--8.8\%. Finally, the physical and shaped experiments show that ping
RTT and single-flow throughput do not predict the training time obtained by
the multi-process NCCL workload.
\end{abstract}


\end{frontmatter}
\hypersetup{
  pdftitle={When Does Periodic Synchronization Improve Time to Accuracy? A Characterization of Data-Parallel Deep Learning over Physical and Emulated Wide-Area Networks},
  pdfauthor={Imane Ettifouri, Mostapha Zbakh, Claude Tadonki}
}

\section{Introduction}
\label{sec:introduction}

Computational efficiency is a central concern in
HPC-supported artificial intelligence applications
\cite{Ettifouri2024HPC}. PyTorch Distributed Data
Parallel (DDP) uses NCCL collectives during every
backward pass. Within a single site, part of this
communication can overlap with gradient computation.  The same schedule becomes rigid when the participating GPUs are split across several sites, because every training step remains tied to the wide-area path.  This matters on shared computing infrastructures,  where the GPUs needed for one job may not be available at any one site.

Periodic synchronization changes this schedule.  Workers take several local
steps and reconcile their models only at predetermined synchronization
boundaries.  LocalSGD uses
a parameter average at those boundaries.  SlowMo also applies momentum to the
sequence of averaged models \cite{wang2020slowmo}.  Fewer boundaries can reduce
communication time, but they also allow the worker models to drift apart
between consecutive parameter averages.  We therefore cannot judge a period
from the duration of one training iteration alone. The same $K$ that shortens
an epoch can change the epoch at which the target accuracy is first reached.

Local-update methods have both theoretical and empirical support
\cite{stich2019local,lin2020local,mishchenko2022proxskip}.  Geo-distributed
systems such as Gaia, StellaTrain, and DreamDDP address related WAN costs with
different mechanisms \cite{hsieh2017gaia,lim2024stellatrain,
tang2026dreamddp}.  Recent studies also apply infrequent communication to
language models and adaptive optimizers \cite{douillard2024diloco,
sani2025photon,iacob2026mtdao}.  We organized the experiments around three
practical decisions.  The first is the choice of $K$ for a fixed training job.
The second is whether the accuracy obtained with an outer correction justifies
the longer time required to reach the 70\% target.  The last is whether
measurements from a shaped
link can be used to anticipate the time on Nancy--Lille.  Rate and delay labels
are not sufficient for this last comparison.  Nancy--Lille is a live route,
and NCCL generates several simultaneous flows rather than the single flow used
for the link measurement.

Under the same experimental setting, we kept the ResNet-50 task, four A100 GPUs, global
batch, optimizer, 100-epoch budget, and three seeds unchanged.  The factors
that vary are the synchronization method, its period $K$, and the network
condition. We compare both DDP and LocalSGD with CPDP, the method introduced in our earlier work
\cite{ettifouri2026controlled}.  In this study, we consider CPDP with an outer
momentum correction.  We do not claim that CPDP is a new algorithm in this
paper. The Lille
sweep uses $K\in\{2,4,8,32\}$.  For Nancy--Lille and the three shaped links, we
use $K\in\{8,32\}$.  In total, the campaign contains 87 complete runs.  We
compare the time to the first 70\% test-accuracy crossing, the time for all 100
epochs, and the highest test accuracy reached during the run.

The contributions are summarized through the following three sets of measurements:
\begin{itemize}
  \item The evaluation contains 87 completed training runs.  Model, global
        batch, optimizer, training budget, and seed set are unchanged across
        the matrix; the synchronization method, $K$, and network condition are
        the controlled factors.  We retain the slower $K=2$ intra-site result
        to make the crossover with DDP visible.
  \item We report \emph{time to target}, \emph{100-epoch training time},
and \emph{peak test accuracy}.
        LocalSGD at $K=32$ reaches the target $2.35\times$ faster than DDP
        intra-site and $3.87\times$ faster on Nancy--Lille.  CPDP reaches a
        higher peak than LocalSGD but crosses the target later.
  \item Rate and delay are varied independently on the shaped links, after
        which the same method-period pairs are evaluated on Nancy--Lille.  The
        observed $2.16$--$3.21\times$ timing gap demonstrates that nominal
        rate and ping RTT cannot be used as a calibration of NCCL training
        time.
\end{itemize}

This paper is an empirical systems study rather than a convergence analysis.
Its purpose is to identify the measurements needed to select an appropriate
synchronization period $K$ for a given training job and path.

\section{Background and Related Work}
\label{sec:related}

\subsection{Conventional Synchronous Data Parallelism}

Synchronous data parallelism is the baseline used throughout our evaluation. Each
worker $i$ computes a gradient on its local mini-batch, an all-reduce forms the
average over the $N$ workers, and only then is the update applied. PyTorch DDP
makes this practical by overlapping bucketed reductions with the backward pass
\cite{li2020pytorch,paszke2019pytorch}, and ring all-reduce implementations such
as Horovod follow the same idea without a central parameter server
\cite{sergeev2018horovod}. On a fast cluster fabric the overlap hides most of
the cost. It does not, however, remove the dependency itself: every step still
waits on a collective, and once the workers are split across sites that
dependency exposes the wide-area path on every step of the run. This is the cost
periodic synchronization sets out to avoid.

Two other lines of work attack the same cost without changing how often workers
communicate, and we separate our contribution from both. The first reduces the
\emph{completion time or placement} of the collective rather than its frequency:
OptiReduce, for instance, bounds collective completion under cloud variability
\cite{warraich2025optireduce}, and StellaTrain schedules training across
heterogeneous, separated GPU clusters \cite{lim2024stellatrain}. The second
reduces the \emph{bytes} in each exchange---through quantization in QSGD
\cite{alistarh2017qsgd}, sparsification with error correction in Deep Gradient
Compression \cite{lin2018dgc}, low-rank factorization in PowerSGD
\cite{vogels2019powersgd}, and the related designs of 3LC, CocktailSGD, and DeMo
\cite{lim2019threeLC,wang2023cocktailsgd,peng2026demo}. Compression is
attractive but not free: a smaller message does not translate into a
proportional time saving once encoding, decoding, and its effect on optimization
are counted \cite{han2024utility}. Because compression changes message
\emph{content} while periodic synchronization changes message \emph{frequency},
the two are largely orthogonal and, in principle, composable. We hold message representation fixed throughout. The timing comparison
therefore measures the combined effects of synchronization frequency, boundary
operations, and the learning trajectory, rather than compression.

\subsection{Local updates and outer momentum}

LocalSGD replaces every-step averaging with blocks of local optimizer steps.
Existing analyses give conditions under which this reduction in communication
preserves convergence \cite{stich2019local,glasgow2022sharp,
mishchenko2022proxskip}.  The admissible number of local steps depends on the problem and becomes more restrictive with heterogeneous data \cite{patel2024limits}.  Empirical work has also reported competitive generalization for post-local schedules \cite{lin2020local}. The interaction between model characteristics and gradient descent variants affects both predictive accuracy and computational cost \cite{Ettifouri2026Gradient}. Learning rate and synchronization interval are coupled \cite{balles2024choice}; in our experiments the learning-rate schedule is held fixed so that the effect of $K$ can be read directly.

The local-update pattern is shared with Federated Averaging
\cite{mcmahan2017fedavg}, but the operating conditions here are different.
There are four continuously available workers, every worker participates at
each boundary, and all samples come from the same training set.  Client
sampling and non-IID partitions are outside the scope of the experiment.  We
also use a fixed $K$ within each run.  Adaptive-period controllers
\cite{tchaye2024adaptive} are relevant to deployment, but allowing $K$ to
change during a run would obscure the controlled rate and delay comparisons.

SlowMo introduced an outer momentum update on the sequence of averaged models
\cite{wang2020slowmo}.  CPDP uses the same type of correction.  Because our
LocalSGD and CPDP implementations synchronize at the same boundaries and
exchange the same tensors, their comparison isolates the effect of the outer
update on the learning trajectory.  Related designs now appear in
foundation-model training: DiLoCo applies an outer optimizer to infrequent
worker updates \cite{douillard2024diloco}; Photon studies decentralized
cross-data-center training \cite{sani2025photon}; CO2 overlaps local
computation and asynchronous communication \cite{sun2024co2}; and MT-DAO and
DES-LOC modify the outer update for adaptive optimizers
\cite{iacob2026mtdao,iacob2026desloc}.  Those systems address larger models
and different runtimes.  Our experiment instead keeps the workload and
hardware fixed while sweeping $K$.

\subsection{Geo-distributed learning and the emulation gap}

Gaia showed that inter-data-center training requires communication policies
that differ from those used inside a cluster, and evaluated its design on both
cloud regions and an emulated WAN \cite{hsieh2017gaia}.  Subsequent systems
address bandwidth heterogeneity through adaptive data parallelism (C-ADP
\cite{chen2025cadp}), WAN-aware scheduling over heterogeneous resources
(StellaTrain \cite{lim2024stellatrain}), or layer-selective communication
overlap (DreamDDP \cite{tang2026dreamddp}).

We retain DDP's collective implementation and vary only synchronization
frequency and the optional outer correction.  This narrower design lets us
measure the joint systems and optimization outcome.  Iteration time records
communication cost but not the number of epochs required to reach a useful
model; peak accuracy records model quality but not when it was obtained.  We
therefore use time-to-accuracy and report the other two quantities alongside
it.

The shaped links and Nancy--Lille serve different experimental purposes.
Shaping provides repeatable rate and delay contrasts on the same Lille hosts.
The physical route supplies the end-to-end measurement for an actual
cross-site run.  Section~\ref{sec:emulation-gap} shows that the two cannot be
interchanged: ping RTT and one \texttt{iperf3} stream do not reproduce the
traffic generated by four NCCL processes.

\section{Synchronization Strategies}
\label{sec:strategies}

\subsection{Notation and common optimizer}

We use $N=4$ data-parallel workers in every run. We denote by $\theta_i^t$ the
parameters of worker $i$ before step $t$, and by $g_i^t$ its stochastic
gradient at that step. Momentum SGD is the inner optimizer for
all three methods.  Each worker receives one quarter of the fixed global batch.
Numbering training steps from 1 within each epoch, synchronization is
performed every $K$ steps after warmup:
\begin{equation}
  \mathcal{S}=\{t:t\bmod K=0\}.
  \label{eq:syncset}
\end{equation}
The final step of each epoch is also forced to synchronize when it does not
already belong to $\mathcal{S}$.

\subsection{DDP}

DDP averages gradients at every step,
\begin{equation}
  \bar g^t = \frac{1}{N}\sum_{i=1}^{N}g_i^t,
  \qquad
  \theta_i^{t+1} =
  \operatorname{OptStep}(\theta_i^t,\bar g^t).
  \label{eq:ddp}
\end{equation}
Because all workers start from identical parameters, use the same averaged
gradient, and apply the same optimizer update, their parameters remain
identical after every DDP step, up to numerical roundoff. This baseline is
synchronized at every training step and is denoted by $K=1$.

\subsection{LocalSGD}

On a step outside $\mathcal{S}$, LocalSGD suppresses DDP's gradient all-reduce.
Worker $i$ then updates its parameters using the following recurrence:
\begin{equation}
  \theta_i^{t+1} =
  \operatorname{OptStep}(\theta_i^t,g_i^t),
  \qquad t\notin\mathcal{S}.
  \label{eq:local}
\end{equation}
For $t\in\mathcal{S}$, the gradients are first averaged for the boundary step.
At a synchronization boundary, the operations are performed as follows. The
optimizer update is followed by a parameter average:
\begin{equation}
  \bar\theta^{t+1} =
  \frac{1}{N}\sum_{i=1}^{N}\theta_i^{t+1},
  \qquad
  \theta_i^{t+1}\leftarrow\bar\theta^{t+1}.
  \label{eq:average}
\end{equation}
The parameter average does not include the inner-optimizer momentum buffers.
Here, LocalSGD denotes this specific implementation, which also averages
boundary-step gradients; it differs from implementations that average only
parameters after a block of entirely local steps.

The training code also measures parameter drift before each reconciliation.
This diagnostic forms a global parameter average through a separate full-model
AllReduce. Its cost is included in the measured training time for both periodic
methods. Thus, a periodic boundary contains a drift-measurement AllReduce and
a parameter-reconciliation AllReduce, in addition to DDP's gradient reductions.
The boundary counts below are not counts of individual collective calls.
Because an epoch contains 195 steps and its final step is always synchronized,
the number of synchronization boundaries is $\lceil195/K\rceil$. This gives
98, 49, 25, and 7 boundaries per epoch for $K=2,4,8,$ and 32, respectively,
compared with 195 for DDP.

\subsection{CPDP}

CPDP performs the same local steps, boundary gradient reduction, and parameter
average as LocalSGD. CPDP differs only through the slow-momentum correction
applied after parameter averaging. At synchronization round $r$, let
$\theta_r^{\mathrm{ref}}$ be the reference model and $v_r$ the outer velocity.
We apply the following recurrence with $\beta=0.3$:
\begin{align}
  \Delta_r &= \bar\theta_r-\theta_r^{\mathrm{ref}},\\
  v_r &= \beta v_{r-1}+\Delta_r,\\
  \theta_{r+1}^{\mathrm{ref}} &=
  \theta_r^{\mathrm{ref}}+v_r,\\
  \theta_{i,r+1} &\leftarrow\theta_{r+1}^{\mathrm{ref}}
  \quad\forall i.
  \label{eq:cpdp}
\end{align}
Here, $i$ indexes workers, whereas $r$ indexes synchronization rounds. The
slow-momentum update is computed locally on each worker after the averaged
parameters are available. It therefore does not introduce an additional
communication collective. LocalSGD and CPDP exchange the same messages at the
same boundaries. A difference in target time can therefore come from the
learning trajectory even when their total wall-clock times for the complete
100-epoch run remain similar.

Both periodic methods use an effective $K=1$ during the five warmup epochs.
When warmup ends, the outer reference and velocity are reset.  This gives the
two methods the same start before the requested synchronization period $K$ is activated.

\section{Experimental Methodology}
\label{sec:methodology}

\subsection{Testbed and physical topology}

All runs were executed on Grid'5000 \cite{bolze2006grid5000}.  Every job uses
two physical nodes, two NVIDIA A100 40\,GB GPUs per node, and one process per
GPU.  The worker count is therefore four in every condition.  The intra-site
and shaped jobs use two Chuc nodes in Lille.  The physical-WAN jobs pair one
Grouille node in Nancy with one Chuc node in Lille.  Worker count and batch per
GPU remain fixed, although the physical comparison necessarily includes the
host and topology differences of the two sites.

The completed Chuc campaign uses PyTorch 2.8, CUDA 12.8, and NCCL 2.27.
Processes communicate through \texttt{br0}.  InfiniBand is disabled so that
inter-node traffic follows the IP path where shaping is applied.  The
physical-WAN launcher also disables NCCL peer-to-peer transport.  Each node
launches two ranks for its two GPUs.

\subsection{Network conditions}

The five conditions are listed in Table~\ref{tab:network}. The Nancy--Lille
connection is a shared operational network path whose background traffic is
not controlled. On this path, one \texttt{iperf3} stream measured 261 Mb/s.
We record this value as link metadata, but we do not use it as the bandwidth
of an NCCL collective. The
four-process training job creates several flows at the same time.  The RTT
recorded for different campaign batches ranges from 8.21 to 18.07 ms.  We
report the range because the route is a production path and did not remain
constant during the campaign.

\begin{table*}[t]
\centering
\caption{Network settings used in the experiments. The shaped delays are
applied on sender egress at both endpoints; their nominal round-trip
contribution is therefore approximately twice the reported value.}
\label{tab:network}
\small
\setlength{\tabcolsep}{6pt}
\begin{tabular}{@{}llll@{}}
\toprule
Condition & Latency/delay setting & Rate information & Scope \\
\midrule
Intra-site
  & No added delay
  & No configured ceiling
  & Lille--Lille \\
Physical WAN
  & 8.21--18.07 ms RTT
  & 261 Mb/s, single \texttt{iperf3} stream
  & Nancy--Lille \\
\texttt{em8\_2000}
  & 8 ms egress per endpoint
  & 2 Gb/s configured ceiling
  & Lille--Lille, \texttt{tc} \\
\texttt{em8\_500}
  & 8 ms egress per endpoint
  & 500 Mb/s configured ceiling
  & Lille--Lille, \texttt{tc} \\
\texttt{em16\_500}
  & 16 ms egress per endpoint
  & 500 Mb/s configured ceiling
  & Lille--Lille, \texttt{tc} \\
\bottomrule
\end{tabular}

\vspace{3pt}
\parbox{0.96\textwidth}{\footnotesize
\emph{Note:} The 261 Mb/s physical-WAN value was measured using one
\texttt{iperf3} stream. It is not the aggregate NCCL collective bandwidth
and should not be compared directly with a configured \texttt{tc} ceiling.}
\end{table*}

For the controlled cases, \texttt{tc netem} was applied to \texttt{br0} on
both Lille nodes.  We configured either 8 or 16 ms on sender egress at each
endpoint.  The nominal round-trip contribution is thus about twice that value.
The ceiling was set to 500 Mb/s or 2 Gb/s.  The
\texttt{em8\_500}/\texttt{em16\_500} pair changes delay at a fixed rate.  The
\texttt{em8\_500}/\texttt{em8\_2000} pair changes rate at a fixed delay.  The
unshaped Lille pair is our local baseline.

These values are inputs to the queue discipline, not measurements of
application throughput.  In particular, \texttt{netem} queueing, its rate
control, packet concurrency, the route, and NCCL flow behavior can all affect
the time seen by training.  We quantify the difference from the physical path
in Section~\ref{sec:emulation-gap}.

\subsection{Workload and training protocol}

The training task is ResNet-50 \cite{he2016resnet} on CIFAR-100
\cite{krizhevsky2009cifar}.  We replaced the ImageNet stem with a
$3\times3$, stride-1 first convolution and removed the first max-pooling layer
to accommodate $32\times32$ images.  The resulting network contains 23,705,252
trainable parameters.  The training transform uses a random crop with
four-pixel padding, a random horizontal flip, and per-channel normalization.
Only normalization is applied at test time.

The global batch size is 256, split into 64 images per GPU.  One epoch contains
195 steps.  All configurations run for 100 epochs with SGD momentum 0.9,
weight decay $5\times10^{-4}$, and base learning rate 0.1.  We use five epochs
of linear warmup followed by cosine decay.  Each configuration is repeated
with seeds 42, 123, and 777.  These seeds set model initialization,
augmentation, and distributed sampling.  Deterministic cuDNN mode is enabled.

Batch normalization uses per-rank mini-batch statistics, and SyncBN is disabled
in every configuration. However, the DDP wrapper retains its default
\texttt{broadcast\_buffers=True}: running-statistic buffers are broadcast from
rank 0 on forwards for which DDP enables buffer synchronization. The setup
therefore uses ordinary batch normalization with DDP buffer broadcasting,
not completely isolated running-statistic buffers. This buffer traffic is
included in training time. The conclusions do not describe a SyncBN workload.

\subsection{Experimental matrix and metrics}

For the intra-site study, we ran DDP and both periodic methods at
$K\in\{2,4,8,32\}$. This gives nine configurations per seed and 27 runs
altogether. For each of the four remaining network conditions, we retained DDP
as the baseline and evaluated LocalSGD and CPDP at $K=8$ and $K=32$. These
experiments add another 60 runs, bringing the complete campaign to 87 runs.
Every run was trained for 100 epochs.

We use time to target (TTT) as the main performance measure. Each epoch timer
covers the training loop and its ending device synchronization and distributed
barrier, including drift diagnostics, but stops before test-set evaluation.
Evaluation time and job setup are excluded; TTT is accumulated training time,
not complete elapsed time to observe the target accuracy. Each rank evaluates
the full test set, and correct-prediction and sample counts are summed across
ranks to obtain the reported accuracy. More precisely,
TTT is the training time accumulated up to and including the first epoch at
which test accuracy reaches 70\%:
\begin{equation}
  \mathrm{TTT}_{70} =
  \sum_{e=0}^{e^\star} T_e,\qquad
  e^\star=\min\{e:A_e\ge70\%\},
  \label{eq:ttt}
\end{equation}
where $e^\star$ is the first epoch index at which test accuracy reaches or
exceeds 70\%, $T_e$ is the measured training time of epoch $e$, and $A_e$
is the test accuracy obtained after that epoch. Setup and queueing delays are not
included. Unlike iteration or epoch time alone, TTT reflects both the system
cost of training and the number of epochs required to reach the target. We
also report the total time spent over the 100 epochs and the highest test
accuracy reached during each run. The tables give the mean and sample standard
deviation over the three seeds. With only three repetitions, these values
describe the observed run-to-run variation; we do not use them to claim
statistical significance for small differences.

We selected 70\% as the common operational threshold before comparing TTT.
Every configuration reaches this level within the 100-epoch budget, which
avoids censored observations and permits a complete comparison across methods
and network conditions. The threshold is a common comparison point; it is not
a claim that 70\% represents state-of-the-art CIFAR-100 accuracy. We also
report peak accuracy and complete 100-epoch time so that the conclusions do
not depend on TTT alone.

\subsection{Data audit}
\label{sec:audit}

Before reading the result files, we generated the complete list of expected
runs from the method, synchronization period, network condition, and seed.
This produced 87 run identifiers. We accepted an aggregate record only when
its identifier belonged to this list, all 100 epochs were completed, and the
run reached the 70\% target.

Raw epoch-level CSV files are available for the 72 intra-site and shaped runs.
We checked that each file contains exactly one row for every epoch from 0 to
99. We then recomputed TTT and peak accuracy directly from those rows. The
recomputed values differ from the corresponding JSON records by no more than
0.02 s for TTT and 0.001 percentage points for peak accuracy. For the 15
Nancy--Lille runs, the available campaign archive retains the aggregate
records but not the epoch-level traces.

We left two diagnostic runs out of the experimental matrix: a two-epoch
checkpoint test and an additional DDP attempt. One of the included runs
(\texttt{em16\_500}, DDP, seed 777) was interrupted after epoch 84 and resumed
from epoch 85. The checkpoint restored the model, optimizer, and random number
generator state of every rank. After merging the two parts, the CSV contains
each epoch from 0 to 99 exactly once. As in all other runs, the reported time
includes training only; the waiting time between the two jobs is not counted.

\section{Results}
\label{sec:results}

\subsection{Intra-site synchronization-period sweep}
\label{sec:intra-results}

LocalSGD does not improve TTT at every period.  At $K=2$ it needs 1371 s to
reach 70\%, compared with 966 s for DDP.  Synchronization is still frequent at
this setting, and each boundary includes a parameter average after the gradient
exchange.  LocalSGD becomes faster at $K=4$ (847 s), then drops to 634 s at
$K=8$ and 411 s at $K=32$.  The last setting is $2.35\times$ faster than DDP
to the target and $2.04\times$ faster over 100 epochs.  Including $K=2$ makes
the crossover visible and prevents the sweep from being read as uniformly
favorable to periodic synchronization.

All configurations were trained for the complete 100-epoch budget. The value
1371 s is only the accumulated training time until LocalSGD with $K=2$ first
reaches 70\% accuracy; the run continues after that crossing.

The TTT gain combines shorter epochs with an earlier target crossing in this
particular experiment. The mean first-crossing epoch is 59.3 for DDP. For
LocalSGD, the corresponding means are 57.7, 57.3, 53.3, and 48.3 at
$K=2,4,8,$ and 32, respectively.
This shift in crossing epoch is specific to the model, optimizer, schedule,
and dataset used here; it should not be interpreted as a general convergence
advantage of larger $K$.

\begin{figure*}[t]
  \centering
  \paperfigure{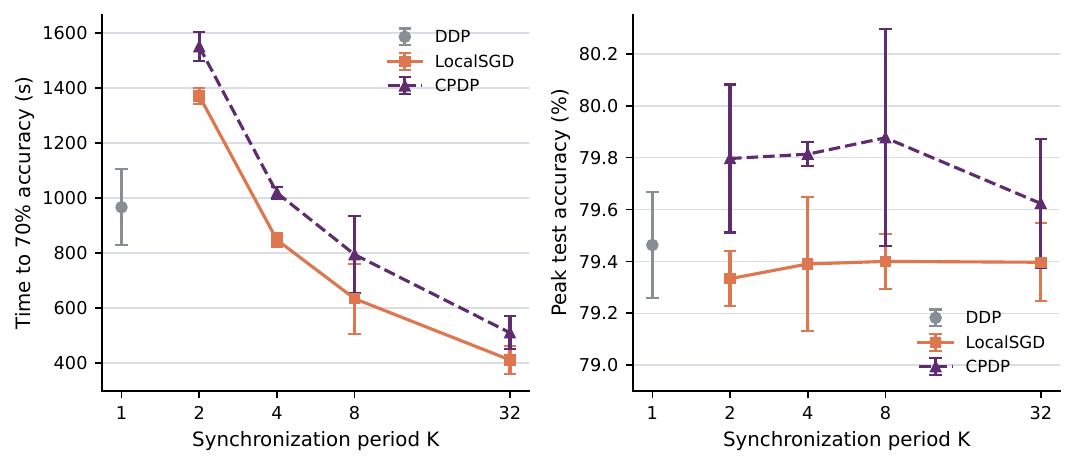}
  \caption{Effect of $K$ in the intra-site runs.  Time to the first 70\%
  test-accuracy crossing is shown on the left, and the best test accuracy
  reached within 100 epochs is shown on the right.  Each marker is the mean of
  three seeds.  Error bars are sample standard deviations.}
  \label{fig:intra-sweep}
\end{figure*}

\begin{table}[t]
\centering
\caption{Peak test accuracy in the intra-site runs. Values are three-seed
means $\pm$ sample standard deviations. The final column reports the
percentage-point difference from DDP.}
\label{tab:accuracy}
\small
\setlength{\tabcolsep}{3pt}
\resizebox{\columnwidth}{!}{%
\begin{tabular}{lrrr}
\toprule
Strategy & $K$ & Peak accuracy & $\Delta$ vs. DDP \\
\midrule
DDP      & 1  & $79.46 \pm 0.20$ & $+0.00$ \\
LocalSGD & 2  & $79.33 \pm 0.11$ & $-0.13$ \\
CPDP     & 2  & $79.80 \pm 0.29$ & $+0.33$ \\
LocalSGD & 4  & $79.39 \pm 0.26$ & $-0.07$ \\
CPDP     & 4  & $79.81 \pm 0.05$ & $+0.35$ \\
LocalSGD & 8  & $79.40 \pm 0.11$ & $-0.06$ \\
CPDP     & 8  & $79.88 \pm 0.42$ & $+0.41$ \\
LocalSGD & 32 & $79.40 \pm 0.15$ & $-0.07$ \\
CPDP     & 32 & $79.62 \pm 0.25$ & $+0.16$ \\
\bottomrule
\end{tabular}%
}
\end{table}

Accuracy, meanwhile, barely moves along the LocalSGD sweep. The LocalSGD means
remain nearly unchanged across the period sweep, ranging from $79.33\%$ to
$79.40\%$ in Table~\ref{tab:accuracy}. At $K=32$, the
LocalSGD mean is only 0.07 points below DDP, although its target time is much
shorter.  CPDP has the highest mean peak accuracy at each tested period.  Its
margin over the matching LocalSGD run is $0.46$, $0.42$, $0.48$, and $0.23$
points at $K=2,4,8,$ and 32, respectively, using the unrounded means.  These
differences are small and have the same direction across the sweep.  With
three seeds, we report that pattern descriptively rather than treating it as a
test of statistical significance.

That accuracy difference does not mean that CPDP finishes earlier.  Its
intra-site TTT is $13$--$25\%$ longer than LocalSGD's, depending on $K$, even
though the two methods perform the same communication operations and have
similar full-run times.  Most of the target-time gap comes from the crossing
epoch.  At $K=8$, for example, CPDP first reaches 70\% after 67.3 epochs on
average, compared with 53.3 for LocalSGD.  The two methods therefore favor
different objectives: CPDP gives the higher eventual peak, while LocalSGD
reaches the selected target earlier.  We return to this choice in
Section~\ref{sec:guidance}.

\subsection{Physical WAN}
\label{sec:physical-results}

\begin{table*}[t]
\centering
\caption{Training time in seconds before test accuracy first reaches 70\%.
Values are three-seed means $\pm$ sample standard deviations. The final
column reports the best speedup relative to DDP under the same network
condition.}
\label{tab:ttt}
\small
\setlength{\tabcolsep}{4pt}
\resizebox{\textwidth}{!}{%
\begin{tabular}{lrrrrrr}
\toprule
Network
& DDP
& LocalSGD $K=8$
& CPDP $K=8$
& LocalSGD $K=32$
& CPDP $K=32$
& Best speedup \\
\midrule
Intra-site
& $966 \pm 139$ & $634 \pm 127$ & $794 \pm 141$
& $411 \pm 51$ & $510 \pm 59$ & $\mathbf{2.35\times}$ \\
Physical WAN
& $2215 \pm 132$ & $936 \pm 54$ & $1203 \pm 53$
& $573 \pm 16$ & $709 \pm 19$ & $\mathbf{3.87\times}$ \\
8 ms, 2 Gb/s
& $7119 \pm 136$ & $2599 \pm 61$ & $3155 \pm 18$
& $1300 \pm 9$ & $1532 \pm 23$ & $\mathbf{5.47\times}$ \\
8 ms, 500 Mb/s
& $28137 \pm 542$ & $10072 \pm 261$ & $12336 \pm 113$
& $4442 \pm 23$ & $5118 \pm 46$ & $\mathbf{6.33\times}$ \\
16 ms, 500 Mb/s
& $30617 \pm 1821$ & $10398 \pm 278$ & $12589 \pm 103$
& $4579 \pm 34$ & $5299 \pm 106$ & $\mathbf{6.69\times}$ \\
\bottomrule
\end{tabular}%
}

\vspace{3pt}
\parbox{0.96\textwidth}{\footnotesize
\emph{Note:} Mean 100-epoch times on the physical WAN were 3661, 1616,
1694, 1024, and 1040 s for DDP, LocalSGD $K=8$, CPDP $K=8$,
LocalSGD $K=32$, and CPDP $K=32$, respectively.}
\end{table*}

\begin{figure*}[t]
  \centering
  \paperfigure{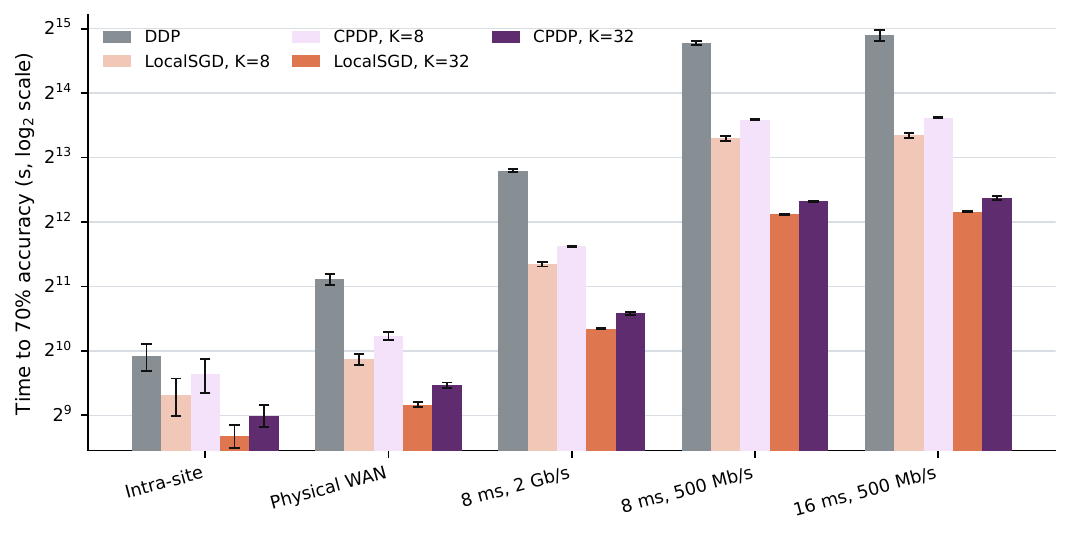}
  \caption{Measured training time before test accuracy first reaches 70\%.
  The vertical axis uses a base-2 logarithmic scale because the shaped
  500 Mb/s runs are much longer than the intra-site and Nancy--Lille runs.
  Bars show three-seed means and error bars show sample standard deviations.}
  \label{fig:ttt}
\end{figure*}

Across all five network conditions, LocalSGD with $K=32$ gives the shortest
time to target, followed by CPDP with $K=32$. Table~\ref{tab:ttt} and
Figure~\ref{fig:ttt} compare the common $K=8$ and
$K=32$ cases.  DDP needs $2215\pm132$ s to reach 70\% on Nancy--Lille.
LocalSGD needs $936\pm54$ s at $K=8$ and $573\pm16$ s at $K=32$, giving
$2.37\times$ and $3.87\times$ speedups.  CPDP reaches the same target in
$1203\pm53$ and $709\pm19$ s.  Both CPDP settings remain faster than DDP, but
the corresponding LocalSGD runs cross the target earlier.

The 100-epoch means have the same ordering: 3661 s for DDP, 1616 s for
LocalSGD at $K=8$, and 1024 s for LocalSGD at $K=32$.  DDP therefore takes
$3.58\times$ as long as the $K=32$ run.  Agreement between the two metrics
shows that the ordering is not caused by the 70\% threshold.

\subsection{Controlled rate and delay}
\label{sec:network-results}

The shaped runs separate the two configured variables.  When the rate remains
at 500 Mb/s, changing egress delay from 8 to 16 ms adds 8.8\% to DDP's TTT.
For the four periodic cases, the increase is between 2.1\% and 3.5\%.  Holding
delay at 8 ms and lowering the rate from 2 Gb/s to 500 Mb/s has a much larger
effect: TTT grows by 295.3\% for DDP and by 234.0--291.0\% for the periodic
methods.  Equivalently, the higher-rate setting removes roughly 70--75\% of the
target time.

In absolute time, DDP increases from $7119\pm136$ s at 2 Gb/s to
$28137\pm542$ s at 500 Mb/s.  LocalSGD at $K=32$ increases from
$1300\pm9$ s to $4442\pm23$ s, and CPDP at $K=32$ from $1532\pm23$ s to
$5118\pm46$ s.  Thus, for this model and message schedule, the tested rate
change has a larger effect than the tested delay change.  The result does not
imply that delay is negligible for other workloads or link regimes.

\begin{figure*}[t]
  \centering
  \paperfigure{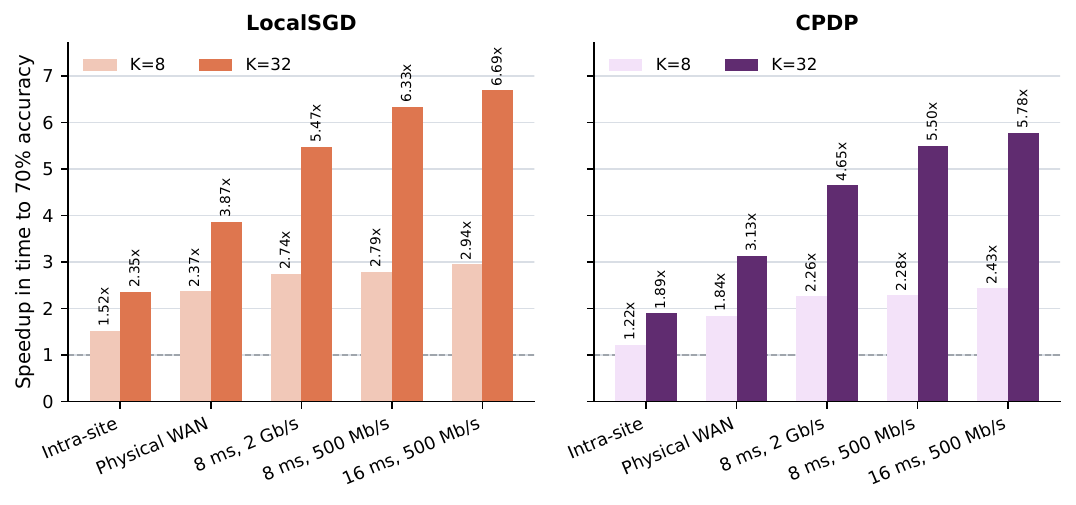}
  \caption{Speedup in time to 70\% test accuracy relative to DDP under the
  same network condition. LocalSGD
  appears on the left and CPDP on the right.  Light bars correspond to $K=8$
  and dark bars to $K=32$.  The horizontal dashed line is DDP parity.}
  \label{fig:speedup}
\end{figure*}

The boundary count helps explain the speedups in Figure~\ref{fig:speedup}.
After warmup, $K=32$ has seven boundaries per epoch, while DDP has 195.
LocalSGD at this period is $2.35\times$ faster intra-site, $5.47\times$ faster
at 2 Gb/s, and $6.33$--$6.69\times$ faster in the 500 Mb/s runs.  The CPDP
speedup increases from $1.89\times$ to $5.78\times$ over the same conditions.
This ordering is consistent with an avoided synchronization boundary becoming
more valuable as the link becomes more restrictive.

\subsection{Mismatch Between Physical-WAN and Shaped-Link Performance}
\label{sec:emulation-gap}

The ordering on Nancy--Lille is opposite to what the nominal rates suggest.
The shaped \texttt{em8\_2000} link has a 2 Gb/s ceiling, while the physical
path has a recorded value of 261 Mb/s.  Even so, the shaped runs take
$3.21\times$ longer for DDP and $2.16$--$2.78\times$ longer for the periodic
methods.  The same ordering appears for all seeds and for the full 100-epoch
time.

The two rate values describe different measurements.  The 261 Mb/s figure is
from one \texttt{iperf3} stream.  The training job runs four NCCL processes and
creates several process-to-process flows at once.  We did not instrument
goodput at each collective, so these data do not identify concurrency as the
cause of the gap.

Other differences remain as well, including topology, queues, hosts,
transport behavior, and NCCL's interaction with the route.  We do not separate
their individual effects.  The supported conclusion is narrower: neither ping
RTT nor a configured or single-flow rate predicts the end-to-end training
time in these runs.  Shaping is useful for changing one input under control.
It is not a timing model for this physical WAN.

\section{Practical Guidance for Selecting the Synchronization Period}
\label{sec:guidance}

The measurements support a deployment procedure, not a universal value of
$K$.

\paragraph{Optimization objective.}
Method selection depends on whether the operating target is an early accuracy
crossing or the best accuracy within a fixed epoch budget.  LocalSGD gives the
earlier crossing in our matrix.  CPDP reaches a somewhat higher peak, but later.
Both quantities are therefore needed when the methods are compared.

\paragraph{Candidate periods.}
The intra-site results are not monotonic over the tested range: $K=2$ is slower
than DDP, whereas $K=32$ is the fastest setting.  A deployment can begin with
short $K=8$ and $K=32$ trials using the same global batch and learning-rate
schedule.  The longer period is useful only when its time saving is acceptable
relative to the accompanying accuracy change.

\paragraph{Collective throughput.}
The relevant network benchmark is the collective executed with the intended
process count and representative tensor sizes.  Ping RTT and single-stream
throughput are insufficient for this purpose.  On the present workload,
increasing $K$ from 8 to 32 reduces the steady-state boundary count from 25 to
seven per epoch, with the largest benefit on the lower-rate links.

\paragraph{Physical-path check.}
The shaped runs are useful for seeing how the training reacts when rate or
delay is changed. They did not, however, reproduce the time measured between
Nancy and Lille. For this reason, we would not choose a configuration from
\texttt{netem} results alone. A short trial on the actual deployment path is
enough to obtain a realistic epoch time and to check how the accuracy begins
to evolve before reserving resources for the complete run.

For our workload, LocalSGD with $K=32$ gives the shortest time to the target.
A shorter period such as $K=8$ may be preferred when operators want to limit
local-model drift, or when a preliminary validation on a different workload
shows that $K=32$ causes an unacceptable accuracy change. CPDP at $K=8$ serves
another objective: it gains about 0.48 peak
accuracy points over LocalSGD, but reaching 70\% takes 21--29\% longer in the
WAN experiments. Thus, the choice depends on whether target time or the best
accuracy within 100 epochs matters more. This is a result for the setup studied
here, not a fixed rule. We would repeat the comparison after changing the
model, batch size, optimizer, or number of workers.

\section{Threats to Validity}
\label{sec:threats}

Several parts of the experiment were deliberately kept fixed so that the
effect of synchronization could be observed more clearly. This also limits
how far the numerical results can be transferred to another training setup.

\paragraph{Workload.}
We used ResNet-50 on CIFAR-100 with one global batch size and four identical
GPUs. The selected values of $K$ worked well in this setting, but another model
or optimizer may react differently to local updates. The same applies when
more workers are used or when the data are not partitioned in the same way.
In particular, both model drift and the amount of exposed communication can
change. We therefore treat $K=32$ as the best point found in this experiment,
not as a general optimum for LocalSGD.

\paragraph{Network.}
Our physical measurements are limited to the Nancy--Lille route and to the
period during which the campaign was run. The RTT was not identical in every
batch, and the link carried production traffic that we could not control.
The shaped experiments have the opposite characteristics: their rate and
delay are controlled, but \texttt{netem} acts at the endpoints and does not
recreate the complete WAN path. We use the two sets of experiments for
different purposes. Shaping shows sensitivity to selected network parameters,
whereas the Nancy--Lille runs show the behavior on one real inter-site path.

\paragraph{Choice of the target.}
We selected 70\% test accuracy before analyzing time to target. The ranking
could be different at another threshold, particularly if two learning curves
cross. This is why we also give the peak accuracy and the complete 100-epoch
time instead of relying on TTT alone. Each configuration was repeated with
three seeds. These repetitions show the variation that occurred in our runs,
but they are too few to support statistical claims about very small
differences.

\paragraph{Implementation.}
Our periodic methods have a specific boundary operation. On a boundary step,
the gradients are reduced, the optimizer update is performed, and the model
parameters are then averaged. The momentum buffers of the inner optimizer are
left local. A LocalSGD implementation that also averages or resets these
buffers should not be assumed to give the same result.

Ordinary batch normalization is used with DDP's default buffer broadcasting,
as described in the training protocol. Consequently, the results do not describe
a SyncBN workload. The extra drift-measurement AllReduce also contributes to
periodic-method time; these measurements should not be interpreted as timing
an uninstrumented implementation. We also disabled NCCL peer-to-peer transport for the physical-WAN
launcher. A launcher tuned specifically for the topology could obtain lower
absolute times than those reported here.

\paragraph{Available traces and the resumed run.}
The archive does not have the same level of detail for every network
condition. Aggregate results are available for all 87 runs, but epoch-level
CSV files are available for 72 of them. For the 15 Nancy--Lille runs, the
current archive retains only the aggregate records.

One DDP run under shaped conditions was interrupted at an epoch boundary and
continued from a checkpoint. The model, optimizer, and random number generator
state of each rank were restored. After joining the two parts, the trace
contains every epoch from 0 to 99 and passes the same checks as the other CSV
files. Nevertheless, because this run was resumed while the others were not,
we keep the restart as an additional possible source of variation.

\section{Reproducibility}
\label{sec:reproducibility}

The experimental methodology, hardware configuration, training protocol,
network settings, and evaluation procedures are described in this manuscript.
The datasets used in this study are publicly available. The experimental
scripts, configuration files, and processed results can be made available
from the corresponding author upon reasonable request.

One field name in the older result files needs clarification. The JSON key
\texttt{final\_accuracy} does not contain the accuracy of the final epoch. It
contains the highest test accuracy reached during the run. We therefore call
this quantity \emph{peak accuracy} throughout the paper.

\section{Conclusion}
\label{sec:conclusion}

This work examines when periodic synchronization reduces the accumulated training time
needed to reach a target accuracy in geo-distributed data-parallel training.
We compare DDP, LocalSGD, and CPDP under intra-site, physical-WAN, and
controlled shaped-link conditions. The results show that periodic
synchronization becomes increasingly beneficial as communication becomes more
restrictive.

Periodic synchronization improves time to target when per-epoch savings
outweigh the boundary overhead and any increase in the number of epochs
required to reach the target.  This condition
is not met by LocalSGD at $K=2$, which is slower than DDP.  At $K=32$,
LocalSGD is the fastest tested configuration to 70\%: $2.35\times$ faster
intra-site, $3.87\times$ faster on Nancy--Lille, and up to $6.69\times$ faster
under shaping.  Its peak accuracy remains within 0.07 percentage points of the
intra-site DDP result.  CPDP occupies a different part of the measured
trade-off, adding 0.23--0.48 peak-accuracy points over LocalSGD while reaching
the target 13--29\% later.

The network experiments explain why this choice cannot be made from $K$ alone.
In the controlled runs, the fourfold rate reduction costs much more than the
tested delay increase.  On the physical path, nominal metadata is not enough
to predict the result: the 2 Gb/s shaped condition is
$2.16$--$3.21\times$ slower than Nancy--Lille.  The configured ceiling and the
physical single-flow measurement are different quantities, and neither is a
measurement of the service obtained by the NCCL collectives.

Selecting $K$ in practice therefore requires time-to-accuracy measurements
with the intended collective workload and a check on the path that will be
used.  The current evidence is limited to one vision task, four GPUs, and the
evaluated links.  Future work should test transformers, heterogeneous
accelerators, additional sites, adaptive periods, and combinations of periodic
synchronization with compression.

\section*{CRediT authorship contribution statement}

\textbf{Imane Ettifouri:}
Conceptualization, Methodology, Software, Validation, Formal analysis,
Investigation, Data curation, Visualization, Writing -- original draft.

\textbf{Mostapha Zbakh:}
Conceptualization, Supervision, Writing -- review and editing.

\textbf{Claude Tadonki:}
Conceptualization, Supervision, Writing -- review and editing.
\section*{Funding}

This work was supported by the National Center for Scientific and Technical
Research (CNRST), Morocco, through the PhD-Associate Scholarship (PASS)
program. The funder had no role in the study design, data collection,
analysis, interpretation of the results, preparation of the manuscript, or
decision to submit the article.

\section*{Declaration of competing interest}

The authors declare that they have no known competing financial interests or
personal relationships that could have appeared to influence the work
reported in this paper.

\section*{Data availability}

The data supporting the findings of this study are available from the
corresponding author upon reasonable request.

\section*{Acknowledgments}

This research was supported by the National Center for Scientific and
Technical Research (CNRST), Morocco, under the PhD-Associate Scholarship
(PASS) program.

The experiments presented in this paper were carried out using the
Grid'5000 testbed. Grid'5000 is supported by a scientific interest group
hosted by Inria and involving CNRS, RENATER, several universities, and other
organizations (\url{https://www.grid5000.fr}).

\section*{Declaration of generative AI and AI-assisted technologies in the manuscript preparation process}

During the preparation of this work, the authors used AI tools to assist with language editing. After using these tools, the authors reviewed and edited the content as needed and take full responsibility for the content of the published article.

\bibliographystyle{elsarticle-num-unpaged}
\bibliography{references}

\end{document}